\documentclass[11pt,a4paper]{article}

\usepackage[a4paper,margin=2.2cm]{geometry}
\usepackage{authblk}
\usepackage{amsmath,amssymb,mathtools,cite,bm}
\usepackage{graphicx}
\usepackage{cleveref}
\usepackage{xcolor}

\begin{document}

\title{Gibbons-Hawking-York boundary action and junction conditions for scalar–tensor $4D$ Einstein-Gauss-Bonnet gravity}

\author[1]{Ernesto F. Eiroa\thanks{eiroa@iafe.uba.ar}}
\author[2,3]{Cristián Martínez\thanks{cristian.martinez@uss.cl}} 
\author[4,5]{Marcos A. Ramirez\thanks{marcos.ramirez@unc.edu.ar}}
\affil[1]{Instituto de Astronom\'{i}a y F\'{i}sica del Espacio (IAFE, CONICET-UBA), Ciudad Universitaria, 1428 Buenos Aires, Argentina.}
\affil[2]{Centro de Estudios Cient\'ificos (CECs), Av. Arturo Prat 514, Valdivia, Chile}
\affil[3]{Facultad de Ingenier\'{\i}a, Universidad San Sebasti\'an, General Lagos 1163, Valdivia, Chile}
\affil[4]{Instituto de Astronom\'ia Te\'orica y Experimental (IATE, CONICET-UNC), 5000 C\'ordoba, Argentina}
\affil[5]{Observatorio Astron\'omico de C\'ordoba, Universidad Nacional de C\'ordoba, 5000 C\'ordoba, Argentina}

\date{}

\maketitle

\begin{abstract}
In this work, we derive the natural boundary terms and the Gibbons-Hawking-York boundary action for the scalar–tensor $4D$ Einstein-Gauss-Bonnet gravity. We use these terms to derive the junction conditions for this theory and analyze their main properties. We compare our results with those obtained in related articles that appear in the literature.     
\end{abstract}

\section{Introduction}

The junction conditions provide the tools for the construction of a new spacetime by joining two manifolds across a hypersurface. One usually speaks of a boundary hypersurface if the matching is regular and of a thin shell when is singular. Thin shells of matter appear in many physical contexts as idealized useful models; in them the energy-momentum tensor at the matching hypersurface is related to the geometries at both sides of it. In general relativity (GR) the junction conditions are determined by the Darmois-Israel formalism \cite{Darmois27,Israel66}. 

Two methods for obtaining the junction conditions for a given theory of gravity can be found in the literature, which correspond to different approaches in theoretical and mathematical physics. They coincide in GR but usually give different results in modified gravity (MG). In the first one, both the curvature and the matter content are represented by a tensor distributions and the field equations are the main objects in the derivation of the junction conditions. Within this context, the junction conditions have been obtained for $f(R)$ theories \cite{Deruelle08,Senovilla13} and for quadratic theories \cite{Reina16}. In quadratic $f(R)$ and also in more general quadratic scenarios they include the possibility of the presence of double layers \cite{Senovilla14,Eiroa17,Reina16}. The extension of the matching conditions to gravity theories with extra scalar degrees of freedom, which includes Lagrangians made of arbitrary functions of the three quadratic invariants constructed out of the Riemann tensor, have been done in \cite{Rosa24}. The junction conditions in unimodular gravity have also been obtained \cite{ellis11}. There is a proposal of a generalization of the allowed distributional objects \cite{ChuTan22}, but it is in tension with previous works.
A second method, inspired in field theory, consists on adding a Gibbons-Hawking-York (GHY) boundary term to the action whose variation, when coupled with matter fields on the boundary, would naturally give junction conditions. In this approach, the junction conditions are derived together with the field equations by requiring that the variation of the action vanishes. Since boundary terms naturally appear in this variation, in order to attain an extreme for the action that do not require extra boundary conditions (independent from the field equations), it is necessary to add an appropriate boundary action whose variation exactly cancels out them. In this framework, the junction conditions are on an equal footing with the field equations. The most frequently used Einstein-Gauss-Bonnet (EGB) matching conditions have been obtained in this way \cite{Myers87,Davis03}. It was also used to derive the junction conditions for general Lovelock theories \cite{Chakraborty17}, for scalar-tensor theories \cite{Padilla12,Aviles19}, for quasi-topological gravity \cite{Bueno25,Bueno26a,Bueno26b}, and recently for higher order gravity theories \cite{Ramirez25}.

Both methods encounter difficulties when applied to general quadratic theories. To interpret distributional solutions of the field equations, one should impose conditions on extrinsic curvature of the shell, arising from restrictions on operations involving distributions. These restrictions make the resulting construction fundamentally different from its counterpart in GR. A separate conceptual difficulty arises in deriving the Gibbons–Hawking–York (GHY) terms for quadratic theories other than Gauss–Bonnet gravity \cite{Dyer09}. The natural boundary terms obtained from varying the action are not always integrable, so  additional assumptions are frequently required to ensure integrability.

The presence of unresolved problems in cosmology and different attempts to obtain a quantum gravity theory have lead to a growing interest in possible extensions of general relativity (GR). In particular, the addition of a Gauss–Bonnet term to the Einstein–Hilbert Lagrangian in the action, yields the most general metric theory of gravity whose field equations are second order and satisfy the appropriate conservation laws \cite{lovelock}. In four spacetime dimensions, however, the Einstein–Gauss–Bonnet (EGB) theory is purely topological and thus dynamically equivalent to general relativity (GR). In order to overcome this issue, a novel theory was proposed a few years ago \cite{glavan20}, obtained by rescaling the coupling constant and taking the limit $D \to 4$ in the $D$-dimensional EGB gravity. But this approach relies on particular solutions, lacks a complete set of field equations, and admits no intrinsically four-dimensional formulation in terms of a covariantly conserved rank-2 tensor \cite{gurses20a,gurses20b}. The resolution of these problems requires the introduction of additional scalar degrees of freedom \cite{gurses20a,gurses20b}. A consistent four-dimensional theory incorporating a Gauss–Bonnet term was subsequently proposed \cite{fernandes20,hennigar20}: besides the metric, it propagates a scalar field, and its full action belongs to the Horndeski class of scalar–tensor theories of gravity. The action is obtained through a regularization procedure that is free of divergences and yields well-behaved, second-order field equations \cite{fernandes20,hennigar20}. This theory, commonly referred to as regularized or scalar–tensor 4D Einstein–Gauss–Bonnet (4DEGB) gravity, includes a nonvanishing contribution resulting from the Gauss-Bonnet term \cite{fernandes20,hennigar20}. Black holes \cite{fernandes20,hennigar20,fernandes21} and neutron stars \cite{saavedra25} have been studied in recent years within the framework of this regularized theory. For a review, see \cite{fernandes22}.

In this article, we obtain the natural boundary terms and the Gibbons-Hawking-York boundary action for $4D$ scalar-tensor Einstein-Gauss-Bonnet gravity, from which we derive the corresponding junction conditions. The paper is organized as follows. In Sec. \ref{method}, we review the basic aspects of 4DEGB theory and we present the method adopted for our calculations. In Sec. \ref{boundary-GHY}, we obtain the boundary term and the GHY action. Then, in Sec. \ref{junction}, we find the junction conditions, while in Sec. \ref{Lichnerowicz} we analyze the consequences of Lichnerowicz condition. Finally, Sec. \ref{Discussion}, we discuss the main features of the junction conditions for this theory. We leave some details of the calculations for the Appendices. We adopt units such that $G=c=1$.

\section{Description of the method}
\label{method}

The scalar-tensor 4DEGB action \cite{fernandes20,hennigar20} reads
\begin{equation} 
\label{4DEGB-action}
S_{\mathrm{4DEGB}}=\frac{1}{16\pi}\int_{\mathcal{M}} d^4 x \sqrt{-g} \left[ R + \gamma \left( 4G^{\mu \nu}\nabla_\mu \phi \nabla_\nu \phi - \phi \mathcal{G} + 4\Box \phi (\nabla \phi)^2 + 2(\nabla \phi)^4\right) \right] + S_m  ,
\end{equation}
where $\phi$ is the scalar field, $R$ is the Ricci scalar, $G_{\mu \nu}$ is the Einstein tensor, and $\mathcal{G}$ is the Gauss-Bonnet term
\begin{equation}\label{eq:GB}
\mathcal{G} = R^2 - 4 R_{\mu \nu} R^{\mu \nu} + R_{\alpha \beta \mu \nu} R^{\alpha \beta \mu \nu} ,
\end{equation}
with $R_{\alpha \beta \mu \nu}$ the Riemann tensor and $R_{\mu \nu}$ the Ricci tensor.
The field equations obtained by varying this action with respect to the metric \cite{fernandes20,hennigar20}, take the form
\begin{equation} \label{feqs0}
G_{\mu \nu} + \gamma \mathcal{H}_{\mu \nu}=8\pi T_{\mu \nu} ,
\end{equation}
with $T_{\mu \nu}$ the energy-momentum tensor and
\begin{equation} \label{feqs}
\begin{aligned}
\mathcal{H}_{\mu\nu} =& 2G_{\mu \nu} \left(\nabla \phi \right)^2-4P_{\mu \alpha \nu \beta}\left(\nabla^\beta \nabla^\alpha \phi - \nabla^\alpha \phi \nabla^\beta \phi\right) +4\left(\nabla_\alpha \phi \nabla_\mu \phi - \nabla_\alpha \nabla_\mu \phi\right) \left(\nabla^\alpha \phi \nabla_\nu \phi - \nabla^\alpha \nabla_\nu \phi\right)\\
&+4\left(\nabla_\mu \phi \nabla_\nu \phi - \nabla_\nu \nabla_\mu \phi\right) \Box \phi +g_{\mu \nu} \Big(2\left(\Box \phi\right)^2 - \left( \nabla \phi\right)^4 + 2\nabla_\beta \nabla_\alpha\phi\left(2\nabla^\alpha \phi \nabla^\beta \phi - \nabla^\beta \nabla^\alpha \phi \right) \Big)\,,
\end{aligned}
\end{equation}
where
\begin{equation*}
P_{\alpha \beta \mu \nu} \equiv - \frac{1}{4} \epsilon_{\alpha \beta \gamma \delta} R^{\rho \sigma \gamma \delta} \epsilon_{\rho \sigma \mu \nu} = R_{\alpha \beta \mu \nu}- 2\, g_{\alpha [\mu}G_{\nu] \beta} - 2\, g_{\beta [\nu} R_{\mu] \alpha},
\end{equation*}
is the double dual of the Riemann tensor and the square brackets denote anti-symmetrization. Note that $\mathcal{H}_{\mu\nu}$ is a second order function in the derivatives of the scalar field $\phi$. By varying with respect to the scalar field $\phi$ another equation is found \cite{fernandes20,hennigar20}
\begin{equation} \label{scalareq}
\begin{aligned}
&R^{\mu \nu} \nabla_{\mu} \phi \nabla_{\nu} \phi - G^{\mu \nu}\nabla_\mu \nabla_\nu \phi - \Box \phi \left(\nabla \phi \right)^2 +(\nabla_\mu \nabla_\nu \phi)^2 
- (\Box \phi)^2 - 2\nabla_\mu \phi \nabla_\nu \phi \nabla^\mu \nabla^\nu \phi = \frac{1}{8}\mathcal{G} \, .
\end{aligned}
\end{equation}
This equation has a conformal invariance under the transformation $g_{\mu \nu} \to g_{\mu \nu} e^{2\sigma}$ and $\phi \to \phi -\sigma$ \cite{fernandes21}. In addition, it is not difficult to see that Eq. (\ref{scalareq}) is completely equivalent to the simple vanishing of the conformal Gauss-Bonnet invariant, $\tilde{\mathcal{G}}=0$ \cite{fernandes20}. Finally, by using the trace of the field equations \eqref{feqs0} and Eq. \eqref{scalareq}, one can find that the scalar field $\phi$ decouples from the metric in one of the field equations to give
\begin{equation}\label{Eq:trace}
R+\frac{\gamma}{2}\mathcal{G} = -8\pi T,
\end{equation}
where $T=g^{\mu \nu} T_{\mu \nu}$ is the trace of $T_{\mu \nu}$. This purely geometric relation is a direct consequence of the conformal invariance of the scalar field equation \cite{fernandes21}.


In what follows, we consider the terms in (\ref{4DEGB-action}) that divert from the Einstein-Hilbert action, namely
\begin{equation}
\label{thisaction}
S = \int_{\mathcal{M}} d^{4}x \, \sqrt{-g} \left( 4 G^{\mu \nu} \nabla_{\mu} \phi \nabla_{\nu} \phi - \phi \mathcal{G} + 4 \Box \phi (\nabla \phi)^{2} + 2 (\nabla \phi)^{4} \right),
\end{equation}
so that
\begin{equation}
\label{completeaction}
S_{\mathrm{4DEGB}}=S_{\mathrm{EH}}+\frac{\gamma}{16\pi}S+S_{m}.
\end{equation}
We can split $S$ into the terms
\begin{equation}
S = S_1+S_2+S_3+S_4,
\end{equation}
where
\begin{eqnarray}
\label{S1}
S_1[g_{\mu \nu},\phi] &= &\int_{\mathcal{M}} d^{4}x \, \sqrt{-g} \left[  4 G^{\mu \nu} \nabla_{\mu} \phi \nabla_{\nu} \phi \right] \\
\label{S2}
S_2[g_{\mu \nu},\phi]  &= &\int_{\mathcal{M}} d^{4}x \, \sqrt{-g} \left[ -\phi \mathcal{G}  \right]\\
\label{S3}
S_3[g_{\mu \nu},\phi]  &= &\int_{\mathcal{M}} d^{4}x \, \sqrt{-g} \left[ 4 \Box \phi (g^{\mu \nu} \nabla_{\mu} \phi \nabla_{\nu} \phi)  \right]\\
\label{S4}
S_4[g_{\mu \nu},\phi] &= &\int_{\mathcal{M}} d^{4}x \, \sqrt{-g} \left[ 2 (g^{\mu \nu} \nabla_{\mu} \phi \nabla_{\nu} \phi)^{2}  \right].
\end{eqnarray}

We will calculate the variation of (\ref{thisaction}) and split them in parts as follows
\begin{equation}
\label{var}
\delta S = \int_{\mathcal{M}} d^{4}x \sqrt{-g} \left({\cal F}_g^{\mu\nu}\delta g_{\mu\nu}+ {\cal F}_\phi\delta\phi\right)+\int_{\partial {\cal M}}d^3x \sqrt{|h|}\delta{\cal B},
\end{equation}
where ${\cal F}_g^{\mu\nu}$ and ${\cal F}_\phi$ are the objects that determine the field equations for the metric and the scalar field respectively. We then define Gaussian normal coordinates $(\eta,x^i)$ around $\Sigma$
\begin{equation}
ds^2 = \epsilon d\eta^2 + h_{ij} (\eta,x^i) dx^i dx^j,
\end{equation}
where $(e_\eta)^{\mu}|_{\Sigma}=n^{\mu}$, and decompose the boundary term $\delta {\cal B}$ by using generalized Gauss-Codazzi identities. Integrating by parts the terms containing $D \delta h$ and discarding boundary-of-boundary expressions we can finally write
\begin{equation}
\label{boundary}
    \delta {\cal B} = {\cal B}_\phi\delta\phi+ {\cal B}^{ij}_h \delta h_{ij} +{\cal B}_{\dot{\phi}}\delta(\partial_{\eta}\phi)+ {\cal B}^{ij}_K\delta K_{ij},
\end{equation}
where $K_{ij}=(e_i)^\mu(e_j)^\nu\nabla_\mu n_{\nu}$ is the extrinsic curvature of the boundary manifold. Let us derive the Gibbons-Hawking-York (GHY) action for this theory. 
The GHY term is defined as an additional boundary action that renders the variational problem under Dirichlet conditions ($\delta g_{\mu\nu}=\delta\phi=0$ at the boundary) solvable by the vanishing of the bulk terms of (\ref{var}) solely (i.e. the field equations), without the need of extra boundary conditions. The variation of the GHY action must cancel out the last two terms of (\ref{boundary}), so its Lagrangian density satisfies 
\begin{equation}
\label{GHYdef}
\delta {\cal L}_{GHY}=-{\cal B}_{\dot{\phi}}\delta(\partial_{\eta}\phi)- {\cal B}^{ij}_K\delta K_{ij}.
\end{equation}

The GHY term can be used in order to derive the junction conditions for the theory as follows. We consider an action over a composed manifold, made of the union of two manifolds with boundary, whose boundaries partially overlap at the timelike submanifold $\Sigma$. The total action, with the supplemented GHY terms and an eventual intrinsic matter-energy Lagrangian in $\Sigma$, reads  
\begin{equation}
\label{action}
{\cal I} = \int_{M_1 \cup M_2} \sqrt{-g} {\cal L} + \int_{\partial M_1\cup\partial M_2}\sqrt{|h|} {\cal L}_{GHY}+ \int_{\Sigma}\sqrt{-h} {\cal L}_{m}.
\end{equation}
In this work we will assume that ${\cal L}_m$ is not a function of $\phi$, so the total variation can be written as
\begin{eqnarray}   
\label{variation}
 \delta{\cal I} &=& \int_{M_1 \cup M_2} \frac{\delta(\sqrt{-g}{\cal L})}{\delta g_{\mu\nu}} \delta g_{\mu\nu} - \frac{1}{2}\int_{\Sigma} \sqrt{-h} S^{ij} \delta h_{ij} + \nonumber \\ && \int_{\Sigma_1\cup\Sigma_2} \left( \left( \sqrt{-h}{\cal B}_h^{ij} + \frac{\delta(\sqrt{-h}{\cal L}_{GHY})}{\delta h_{ij}}  \right) \delta h_{ij} +\sqrt{-h}\left({\cal B}_\phi+\frac{\delta {\cal L}_{GHY}}{\delta \phi}\right)\delta\phi \right)+ \nonumber \\ &&   \int_{\partial(M_1\cup M_2)} \left( \left( \sqrt{|h|}{\cal B}_h^{ij} + \frac{\delta(\sqrt{|h|}{\cal L}_{GHY})}{\delta h_{ij}}  \right) \delta h_{ij} + \sqrt{|h|}\left({\cal B}_\phi+\frac{\delta {\cal L}_{GHY}}{\delta \phi}\right)\delta\phi\right),\nonumber \\ && 
\end{eqnarray}
where $S^{ij}\equiv-2\delta {\cal L}_m/\delta h_{ij}-{\cal L}_m h^{ij}$, and $\Sigma_1$ and $\Sigma_2$ denote the parts of the respective boundaries $\partial M_1$ and $\partial M_2$ that are identified with the shell $\Sigma$. We will not take into account the last term of (\ref{variation}) since it represents an outer boundary term that should be controlled by an asymptotic prescription, which is outside of the scope of the present paper. 

The vanishing of the terms of (\ref{variation}) involving integrals over $\Sigma$ imply two different types of junction conditions, one associated with $\delta \phi$, i.e. the scalar degree of freedom, and the other one with $\delta h_{ij}$, i.e. the geometric degrees of freedom. Since we are assuming that the matter-energy Lagrangian does not depend on $\phi$, for the scalar degree of freedom the continuity of ${\cal J}_{\phi}$, defined as
\begin{equation}
\label{Jphi}
{\cal J}_{\phi}= {\cal B}_{\phi}+\frac{\delta {\cal L}_{GHY}}{\delta\phi} \;\;\; , \;\;\; [{\cal J}_{\phi}]=0,
\end{equation}
is the corresponding junction condition. On the other hand, the junction conditions for the geometric degrees of freedom are
\begin{equation}
\label{junction}
\left[{\cal J}_h^{ij}\right]=\frac{1}{2}S^{ij}.
\end{equation}
where
\begin{equation}
\label{Jh}
{\cal J}_h^{ij}= {\cal B}_h^{ij} + \frac{\delta{\cal L}_{GHY}}{\delta h_{ij}}+\frac{1}{2}{\cal L}_{GHY}h^{ij}.
\end{equation}

In the case of the action (\ref{completeaction}), with their corresponding coupling constants, the junction conditions for the geometric degrees of freedom can be written as
\begin{equation}
\label{thisjunction}
\left[{\cal J}^{ij}_{h,4DEGB}\right]=\frac{1}{16 \pi}\left[K h^{ij}-K^{ij}+\gamma{\cal J}_h^{ij}\right]=\frac{1}{2} S^{ij},
\end{equation}
where ${\cal J}_h^{ij}$ stands for the corresponding object for the action (\ref{thisaction}), the non-linear part of (\ref{completeaction}), which is the one we will derive in this work.

\section{Boundary term and GHY action}
\label{boundary-GHY}

We introduce in this Section the results for the theory described by (\ref{thisaction}). The calculations for each term of the action, defined in (\ref{S1}) to (\ref{S4}), are detailed in the Appendices. The boundary term components, as presented in (\ref{boundary}), after a Gauss-Codazzi decomposition, can be written as
\begin{eqnarray}
{\cal B}_{\phi} &=& 4(\partial_\eta\phi(K^2-K^{ij}K_{ij}-\epsilon \hat{R})+2\epsilon(D_jK^{ij}-D^iK)D_i\phi) \nonumber\\
&&+8\epsilon(\epsilon K(\partial_{\eta}\phi)^2+(\partial_\eta\phi)D^2\phi-D^i\phi D_i(\partial_\eta\phi)+K^{ij}D_i\phi D_j\phi) \nonumber \\
&& + 8((\partial_\eta\phi)^3+\epsilon(D\phi)^2\partial_\eta\phi) \\
{\cal B}^{ij}_h &=& 2\epsilon\left(-(\epsilon(\partial_\eta\phi)^2+(D\phi)^2)K^{ij}-2\partial_\eta\phi D^iD^j\phi \right. \nonumber\\
&&\left.+(2\partial_\eta\phi D^2\phi+K_{lm}D^l\phi D^m\phi+\epsilon K(\partial_\eta\phi)^2)h^{ij} \right) -\phi {\cal B}^{ij}_{h,GB} \nonumber \\
&&+8\epsilon(D^kK^{ij}-D^iK^{jk}-2D_lK^{l[i}h^{k]j}+2D^{[i}Kh^{k]j})D_k\phi \nonumber \\ 
&& +4(K^i_m K^{jm}-KK^{ij}+\frac12(K^2-K_{lm}K^{lm})h^{ij}+\epsilon\hat{G}^{ij})\partial_\eta\phi \nonumber\\
&& + 2((\partial_\eta\phi)^3+\epsilon(D\phi)^2\partial_{\eta}\phi) h^{ij} \\
\label{Bphi}
{\cal B}_{\dot{\phi}}&=&4((\partial_\eta\phi)^2+\epsilon(D\phi)^2) \\
\label{BK} 
{\cal B}^{ij}_K &=&  4\epsilon\left((D\phi)^2h^{ij} - D^i\phi D^j\phi\right)-\phi{\cal B}^{ij}_{K,GB} ,
\end{eqnarray}
where $D$ denotes intrinsic boundary derivatives and geometric quantities with a hat are defined with the intrinsic metric $h_{ij}$. The tensors ${\cal B}^{ij}_{K,GB}$ and ${\cal B}^{ij}_{h,GB}$ are the correspondent ${\cal B}_K$ and ${\cal B}_h$ components defined in (\ref{boundary}) for Gauss-Bonnet gravity \cite{Ramirez25}, namely
\begin{eqnarray}
{\cal B}^{ij}_{h,GB}&=&4\epsilon\left(\frac12(K_{lm}K^{lm}-K^2)K^{ij}+KK^i_mK^{mj}-K^{ik}K^{jl}K_{kl}-K_{kl}\hat{R}^{iklj}+\frac12\hat{R}K^{ij}\right. \nonumber \\
&& \left.-2K^{(i}_k\hat{R}^{j)k} +2D_kD^{(i}K^{j)k}-D^2K^{ij}-D^iD^jK+(D^2K-D_kD_lK^{kl})h^{ij} \right) \nonumber \\
&& \\
{\cal B}^{ij}_{K,GB} &=& -4\left(2KK^{ij}-2K^{ik}K^j_k+(K^{lm}K_{lm}-K^2)h^{ij}-2\epsilon\hat{G}^{ij}\right). 
\end{eqnarray}


The expressions (\ref{Bphi}) and (\ref{BK}) are the ones that should be compensated by the GHY Lagrangian. As detailed in the Appendices, the following expression satisfies (\ref{GHYdef}) under Dirichlet conditions 
\begin{equation}
\label{GHY}
{\cal L}_{GHY}=4\epsilon(D^i\phi D^j\phi-(D\phi)^2h^{ij})K_{ij}-\phi{\cal L}_{GHY,GB}-4\left(\frac{1}{3}(\partial_\eta\phi)^3+\epsilon(D\phi)^2\partial_\eta\phi\right),
\end{equation}
where ${\cal L}_{GHY,GB}$ is the GHY Lagrangian density for Gauss-Bonnet gravity, as obtained in \cite{Davis03}, namely
\begin{equation}
{\cal L}_{GHY,GB}=4\left(K^{ij}K_{ij}K-\frac{1}{3}K^3-\frac{2}{3}K^{ij}K_{jk}K^k_i-2 \epsilon\hat{G}^{ij}K_{ij}\right).
\end{equation}
It is noteworthy that the GHY Lagrangian is purely algebraic in $K_{ij}$, with a linear term and a third order term, the latter being contributed solely by the $S_2$ term of (\ref{thisaction}). It is also of (differential) first order in $\phi$, it contains no higher-order derivatives, and, algebraically, it is of third order in $\partial_\eta\phi$.

\section{Junction conditions}
\label{Junction}

The junction conditions (\ref{Jphi}) and (\ref{junction}) for a timelike thin shell ($\epsilon=1$) are determined by the objects

\begin{eqnarray}
\label{Jphitotal}
 {\cal J}_\phi   &=& 4\left(2(\partial_\eta\phi)^3+2 K(\partial_\eta\phi)^2+(\partial_\eta\phi)(K^2-K^{ij}K_{ij}-\hat{R}+4D^2\phi+2(D\phi)^2) \nonumber \right. \\ 
 &&+\frac13 K^3+\frac23 K^{ij}K_{jk} K^k_i-K^{ij}K_{ij}K+2D^2\phi K\nonumber \\
 && \left.+2(-D_iD_j\phi +D_i\phi D_j\phi+\hat{G}_{ij})K^{ij} \right),
\end{eqnarray}

\begin{eqnarray}
{\cal J}_h^{ij} &=&2(((D\phi)^2-(\partial_\eta\phi)^2)K^{ij}-2(\partial_\eta\phi)D^iD^j\phi+2KD^i\phi D^j\phi-4K^{k(i}D^{j)}\phi D_k\phi\nonumber \\
&& +(2(\partial_\eta\phi)D^2\phi+2K_{lm}D^l\phi D^m\phi+((\partial_\eta\phi)^2-(D\phi)^2)K)h^{ij}) 
\nonumber \\
    && +4\left(\left(K D^2\phi - K^{kl}D_kD_l\phi\right)h^{ij} - K^{ij}D^2\phi
  - K D^iD^j\phi + 2K_k{}^{(i}D^{j)}D^k\phi\right) 
    \nonumber \\ 
&& +4(K^i_m K^{jm}-KK^{ij}+\frac12(K^2-K_{lm}K^{lm})h^{ij}+\hat{G}^{ij})(\partial_\eta\phi) \nonumber\\
&& +4(\partial_{\eta}\phi)\left(\frac{1}{3}(\partial_\eta\phi)^2h^{ij}+D^i\phi D^j\phi\right).
\end{eqnarray}
We refer the reader to the Appendices for detailed calculations exhibiting the contributions of each term (\cref{S1,S2,S3,S4}).


If we group the terms proportional to $h^{ij}$ and rearrange them in decreasing order of the variables that might exhibit a discontinuity at the thin shell ($K^{ij}$ and $\partial_{\eta}\phi$) we get
\begin{eqnarray}
\label{Jhtotal}
{\cal J}_h^{ij} &=& \frac43 h^{ij}(\partial_\eta\phi)^3+2(Kh^{ij}-K^{ij})(\partial_\eta\phi)^2  \nonumber \\ 
&& + 4\left(K^{im}K^j_m-KK^{ij}+\frac12(K^2-K^{lm}K_{lm}+2D^2\phi)h^{ij}-D^iD^j\phi+D^i\phi D^j\phi+\hat{G}^{ij}\right)(\partial_\eta\phi)\nonumber \\
&& 
\nonumber \\
&& 
- 4K^{ij}D^2\phi - 4K D^iD^j\phi + 8K_k{}^{(i}D^{j)}D^k\phi+ 2(D\phi)^2 K^{ij} - 8K^{k(i}D^{j)}\phi D_k\phi +4KD^i\phi D^j\phi 
\nonumber \\
&& +\left(
4K D^2\phi - 4K^{kl}D_kD_l\phi+4K_{lm}D^l\phi D^m\phi-2(D\phi)^2K \right)h^{ij}. 
\end{eqnarray}
This expression is second order and quasilinear in $\phi$, and the principal term only contains intrinsic derivatives (there are no $\partial^2_{\eta}\phi$ terms). In $(\partial_{\eta}\phi)$ the expression is algebraically of third order. It also purely algebraic and second order in $K_{ij}$, and all second order terms are contributed by $S_2$. 

Replacing (\ref{Jhtotal}) into (\ref{thisjunction}) and taking traces one can find a relation analogue to (\ref{Eq:trace}) for the junction conditions, namely
\begin{equation}
\label{junctrace}
\left[ K + \gamma \left( K K_{ij}K^{ij} - \frac13 K^3
 - \frac23 K^{i}{}_{j}K^{j}{}_{k}K^{k}{}_{i}
 - 2 \hat G_{ij}K^{ij} \right) \right] = 4\pi S,
\end{equation}
where we have used the continuity of (\ref{Jphitotal}) to prove that all quantities related to the scalar field vanish. In particular, this implies that if one assumes that the extrinsic curvature is continuous then the intrinsic stress-energy tensor must be traceless.

\section{Lichnerowicz condition}
\label{Lichnerowicz}

When following a distributional approach to derive junction conditions based on the field equations, one often must impose very restrictive conditions on the quantities that exhibit discontinuities at the thin shell. For general gravity theories whose Lagrangian densities are constructed from scalars made out of the Riemann tensor \cite{senovilla26}, the Lichnerowicz condition, i.e. the continuity of the extrinsic curvature, must be imposed.   
This condition is then a natural assumption in order to compare junction conditions obtained with different methods. 

Under Lichnerowicz condition both junction conditions simplify considerably. The continuity of (\ref{Jphitotal}) implies  
\begin{equation}
\label{JphiLic}
2[(\partial_\eta\phi)^3]+2K[(\partial_\eta\phi)^2]+(K^2-K^{ij}K_{ij}-\hat{R}+4D^2\phi+2(D\phi)^2)[\partial_\eta\phi]=0.
\end{equation}
This equation is trivially satisfied if $\partial_\eta\phi$ is continuous on the shell, and it allows non-trivial jumps $[\partial_\eta \phi]\neq 0$ in a very restrictive way. Replacing $\partial^+_{\eta}\phi=[\partial_\eta \phi]+\partial_\eta^-\phi$, the jump (when non-trivial) 
must be a root of the quadratic expression
\begin{equation}
\label{PhiLic}
[\partial_\eta \phi]^2+(3\partial^-_\eta \phi+K)[\partial_\eta \phi]+\left(3(\partial^-_\eta \phi)^2+2K\partial^-_\eta \phi+2D^2\phi+(D\phi)^2+\frac12(K^2-K^{ij}K_{ij}-\hat{R})\right)=0.
\end{equation}
In turn, the discriminant of (\ref{PhiLic}) is a quadratic expression in $\partial^-_\eta\phi$ as follows
\begin{equation}
-3(\partial^-_\eta\phi)^2-2K\partial^-_\eta\phi-8D^2\phi-4(D\phi)^2+2K^{ij}K_{ij}-K^2+2\hat{R},
\end{equation}
from which we find a condition for having roots of (\ref{PhiLic}) that does not involve the normal derivative 
\begin{equation}
\label{Delta}
\Delta=K_{ij}K^{ij}-\frac13 K^2 + \hat{R}-4D^2\phi-2(D\phi)^2>0.
\end{equation}
If $\Delta>0$ then (\ref{PhiLic}) has roots if and only if
\begin{equation}
\label{normaljumpcon}
\left|\partial^-_\eta\phi+\frac13 K\right| \leq \sqrt{\frac23\Delta},
\end{equation}
and the roots are
\begin{equation}
\label{normaljump}
[\partial_\eta\phi]_{1,2} =-\frac32\left(\partial^-_\eta\phi+\frac{K}{3}\right)\pm \sqrt{\frac{\Delta}{2}-\frac34\left(\partial^-_\eta\phi+\frac{K}{3}\right)^2}.
\end{equation}
In this way, junction condition (\ref{Jphitotal}) under Lichnerowicz condition is compatible with a discontinuous $\partial_\eta\phi$ at the shell if both (\ref{Delta}) and (\ref{normaljumpcon}) are satisfied. In that case, the jump is determined as one of the two possible values given in (\ref{normaljump}). In particular, $\partial_\eta\phi$ at one of the sides can have two possible values that are functions of the value at the other side and continuous functions at the shell, namely
\begin{equation}
\partial^+_\eta\phi=-\frac12 \partial^-_\eta\phi-\frac{K}{2}\pm \sqrt{\frac{\Delta}{2}-\frac34 \left(\partial^-_\eta\phi+\frac{K}{3}\right)^2}.
\end{equation}
As expected, this expression is symmetric under the reversal of the normal vector. This can be made explicit by means of a symmetric expression equivalent to (\ref{JphiLic}) (when $[\partial_\eta\phi]\neq0$) as follows 
\begin{equation}
(\partial^+_\eta\phi+\partial^-_\eta\phi)^2-\partial^+_\eta\phi\partial^-_\eta\phi+K(\partial^+_\eta\phi+\partial^-_\eta\phi)+\frac{K^2}{3}=\frac{\Delta}{2},
\end{equation}
from which the following relation can be deduced
\begin{equation}
\left([\partial_\eta\phi]_+ + \frac23 K\right)^2 + \frac13[\partial_\eta\phi]^2=\frac23\Delta,
\end{equation}
where $[\partial_\eta\phi]_+=\partial^+_\eta\phi+\partial^-_\eta\phi$. Provided $\Delta>0$, this relation implies the following bounds
\begin{eqnarray}
\left|[\partial_\eta\phi]_+ + \frac23 K \right| &\leq& \sqrt{\frac23 \Delta} \\
|[\partial_\eta\phi]| & \leq & \sqrt{2\Delta},
\end{eqnarray}
and, for a given $\Delta$ function, the different possible values of $[\partial_\eta\phi]$ and $[\partial_\eta\phi]_+$ compatible with (\ref{JphiLic}) can be parametrized with an angle parameter $\alpha$ such that
\begin{eqnarray}
\label{partialphiparam}
\left[\partial_\eta\phi\right]_+ + \frac23 K & = & \sqrt{\frac23 \Delta} \cos(\alpha) \nonumber \\
\left[\partial_\eta\phi\right] & = &    \sqrt{2 \Delta} \sin(\alpha).
\end{eqnarray}

On the other hand, equation (\ref{junction}) under Lichnerowicz condition can be written as
\begin{equation}
\label{JhLic}
S^{ij}= [\partial_\eta\phi]\left(\frac83 h^{ij}\left(\frac{\Delta}{2}-\frac{K^2}{3}-K[\partial_\eta\phi]_+\right)+4(Kh^{ij}-K^{ij})[\partial_\eta\phi]_+ + C^{ij}  \right),
\end{equation}
where $C^{ij}$ is defined as 
\begin{equation}
   C^{ij}= 8\left(K^{im}K^j_m-KK^{ij}+\frac12(K^2-K^{lm}K_{lm}+2D^2\phi)h^{ij}-D^iD^j\phi+D^i\phi D^j\phi+\hat{G}^{ij}\right).
\end{equation}

Since (\ref{JphiLic}) reduces the degrees of freedom for the possible values of $\partial^\pm_\eta\phi$, it is expected that Lichnerowicz condition heavily restricts the possible structure of $S^{ij}$ compatible with the junction conditions. We can analyse the possible forms that $S^{ij}$ might acquire by replacing (\ref{partialphiparam}) into (\ref{JhLic}) as follows
\begin{equation}
S^{ij}=4\sqrt{2\Delta}\sin(\alpha)\left(\sqrt{\frac{2\Delta}{3}}\left(\frac13K h^{ij}-K^{ij}\right)\cos(\alpha) + {\cal S}^{ij} \right),
\end{equation}
where
\begin{eqnarray}
{\cal S}^{ij}&=& \frac23KK^{ij}+\left(\frac{\Delta}{3}-\frac{4}{9}K^2\right)h^{ij} + \frac14 C^{ij} \nonumber \\
&=& 2K^{im}K^j_m - \frac43 K K^{ij} + \frac13 \left(\frac43 K^2 - 2K^{lm}K_{lm}+2D^2\phi - 2(D\phi)^2+\hat{R}\right)h^{ij} \nonumber \\ 
&& - 2D^iD^j\phi + 2D^i\phi D^j\phi + 2\hat{G}^{ij}.
\end{eqnarray}
It is straightforward to see that this tensor has vanishing trace. This implies that, since the trace of $S^{ij}$ must be proportional to the trace of ${\cal S}^{ij}$, the Lichnerowicz condition together with the junction conditions imply that the trace of the intrinsic stress-energy tensor must vanish, as mentioned after (\ref{junctrace}). We conclude that, in this theory, it is possible to construct a thin shell with a $C^1$ metric (smooth extrinsic curvature) supported by a discontinuous normal derivative of the scalar field, but only if the intrinsic stress-energy tensor is traceless, a quality satisfied by conformally invariant fields (for example, a photon gas shell).   


\section{Final comments and conclusions}
\label{Discussion}

The mathematical structure of (\ref{thisjunction}) can be compared to different junctions conditions obtained in the literature for other theories. In general, the junction conditions to theories of gravity whose actions involve additional fields or that are higher-order with respect to the Riemann tensor are more algebraically and differentially involved than Darmois-Israel conditions of GR. The degree of complexity strongly depends on the structure of the action and, when defined, the resulting GHY Lagrangian.  



In a previous work \cite{Padilla12}, the boundary terms, the GHY terms, and the corresponding junction conditions for a large class of scalar-tensor theories were obtained with the same method as the one used in this work. 
This class includes a theory whose field equations coincide with (\ref{feqs}) \cite{kobayashi11}. The term whose equivalence is non-trivial is $S_2$, which is of second order in the Riemann tensor. In the notation of \cite{Padilla12}, the class is parametrized by four two-variable real valued functions $(k,G_3,G_4,G_5)$, and the {\it on-shell} equivalent theory to (\ref{S2}) is defined by \cite{kobayashi11}

\begin{equation}
\label{GBequiv}
k(\phi,X)=G_3(\phi,X)=G_4(\phi,X)=0 \;\;\;\;, \;\;\;\; G_5(\phi,X)=4 \ln (|X|),
\end{equation}
where $X=1/2(\nabla \phi)^2$. Its Lagrangian density can be written as
\begin{equation}
\label{STeq}
{\cal L}_{STeq} = 4\ln(|X|)G^{\mu\nu}\nabla_{\mu}\nabla_{\nu}\phi - \frac{2}{3X}\left((\Box\phi)^3 + 2\nabla^{\mu}\nabla_{\nu}\phi\nabla^{\nu}\nabla_{\alpha}\phi\nabla^{\alpha}\nabla_{\mu}\phi - 3\Box\phi\nabla_{\mu}\nabla_{\nu}\phi\nabla^{\mu}\nabla^{\nu}\phi\right).
\end{equation}

The corresponding junction conditions of \cite{Padilla12} (Eqs. 3.18 and 3.22 of that reference evaluated through the functions (\ref{GBequiv})) are quite complicated in general, but one can notice a few important points that prove that these junction conditions, for the theory {\it on-shell} equivalent to (\ref{S2}), do not fully match with the ones obtained in this work (\ref{S2juncphi}, \ref{S2junch}). 
The most evident difference appears in Eq. 3.22, since it is differentially of first order in the extrinsic curvature, while (\ref{S2juncphi}) is purely algebraic. This difference is not surprising since, even though bulk variations do coincide, junctions conditions are obtained from boundary contributions of the total variation, and the boundary terms corresponding to (\ref{S2}) are completely different to the ones of (\ref{STeq}).

We have obtained the boundary terms, the Gibbons--Hawking--York action and the
junction conditions for scalar--tensor 4D Einstein--Gauss--Bonnet gravity. The corresponding boundary Lagrangian is algebraic and third order in $K_{ij}$ and contains no derivatives of $\phi$ of order higher than one. The metric junction condition is quadratic in $K_{ij}$, while the scalar condition is cubic in $K_{ij}$, and both are purely algebraic in the extrinsic curvature. The trace of ${\cal J}^{ij}_h$ obeys a purely geometric relation (\ref{junctrace}), the junction counterpart of (\ref{Eq:trace}). Consequently, when $K_{ij}$ is continuous, the shell stress-energy tensor must be traceless, although a discontinuity in $\partial_\eta\phi$ can still support a nontrivial shell made of a (intrinsic) scale invariant field.




\section*{Acknowledgements}

This research has been partially funded by ANID FONDECYT grants 1241835 and 1262197. EFE and MAR are funded by CONICET.

\appendix

\section{Analysis of $S_1$}
Let us calculate the variation of the first term. We first define the tensor
\begin{equation}
{\cal D}^{\mu\nu}=\nabla^{\mu}\phi\nabla^{\nu}\phi-\frac{1}{2} Xg^{\mu\nu}.  
\end{equation}
And express the variation of $S_1$ by means of
\begin{eqnarray}
  \delta \left(4G^{\mu\nu}\nabla_\mu\phi\nabla_\nu\phi\right)&=&4\left({\cal D}^{\mu\nu}\delta R_{\mu\nu}-2\left(R^{\alpha\mu}\nabla^{\nu}\phi\nabla_{\alpha}\phi-\frac{1}{2}XR^{\mu\nu}\right)\delta g_{\mu\nu} \right. \nonumber \\
  && \left. +\frac{1}{2}(R\nabla^{\mu}\phi\nabla^{\nu}\phi-XR^{\mu\nu})\delta g_{\mu\nu}\right)+8G^{\mu\nu}\nabla_{\mu}\phi \delta(\nabla_{\nu}\phi), \nonumber \\ && 
\end{eqnarray}
where ${\cal D}^{\mu\nu}$ collects all the terms that are contracted with $\delta R_{\mu\nu}$. We then use 
\begin{equation}
\delta R_{\mu\nu}=\nabla_{\alpha}\delta \Gamma^\alpha_{\mu\nu}-\nabla_\nu\delta\Gamma^\alpha_{\mu\alpha} 
\end{equation}
and
\begin{equation}
\delta \Gamma^\alpha_{\mu\nu}=\frac{1}{2}g^{\alpha\beta}(\nabla_{\mu}\delta g_{\nu\beta}+\nabla_{\nu}\delta g_{\mu\beta}-\nabla_{\beta}\delta g_{\mu\nu}).
\end{equation}
After integration by parts we obtain
\begin{eqnarray}
{\cal D}^{\mu\nu}\delta R_{\mu\nu} &=& \left(\nabla_\alpha\nabla^{\mu} {\cal D}^{\alpha\nu} - \frac{1}{2}\Box{\cal D}^{\mu\nu}-\frac12\nabla_\alpha\nabla_\beta{\cal D}^{\alpha\beta}g^{\mu\nu}\right)\delta g_{\mu\nu}\nonumber \\
&&+\nabla_{\alpha}\left({\cal D}^{\mu\nu}\delta\Gamma^\alpha_{\mu\nu}-{\cal D}^{\mu\alpha}\delta\Gamma^\nu_{\mu\nu}+\frac12\left(\nabla^{\alpha}{\cal D}^{\mu\nu}-2\nabla^{\mu}{\cal D}^{\nu\alpha} +\nabla_{\beta}{\cal D}^{\alpha\beta}g^{\mu\nu}\right)\delta g_{\mu\nu}\right) \nonumber \\
\label{DR}&&
\end{eqnarray}


The field equations for the metric can be then written as follows
\begin{eqnarray}
\label{FgS1}
{\cal F}^{\mu\nu}_g&=&4\left(\nabla_\alpha\nabla^{(\mu} {\cal D}^{\nu)\alpha} - \frac{1}{2}\Box{\cal D}^{\mu\nu}-\frac12\nabla_\alpha\nabla_\beta{\cal D}^{\alpha\beta}g^{\mu\nu} +\frac12(X R^{\mu\nu}+R\nabla^\mu\phi\nabla^\nu\phi) \right. \nonumber \\ 
&& \left. - 2R^{\alpha(\mu}\nabla^{\nu)}\phi\nabla_{\alpha}\phi+\frac12G^{\alpha\beta}\nabla_\alpha\phi\nabla_{\beta}\phi g^{\mu\nu} \right).
\end{eqnarray}
The first three terms inside parenthesis in (\ref{FgS1}) represent a second order differential operator acting on ${\cal D}^{\mu\nu}$. It can be simplified as
\begin{eqnarray}
&&\nabla^{\mu}\nabla^{\nu}\phi\Box\phi-\nabla^\alpha\nabla^{(\mu}\phi\nabla_\alpha\nabla^{\nu)}\phi+R^{\mu\alpha\beta\nu}\nabla_\alpha\phi\nabla_\beta\phi \nonumber \\
&&+\frac12g^{\mu\nu}(\nabla_\alpha\nabla_\beta\phi\nabla^\alpha\nabla^\beta\phi+R^{\alpha\beta}\nabla_\alpha\phi\nabla_\beta\phi-(\Box\phi)^2),
\end{eqnarray}
and hence the field equations are of second order in $\phi$. We then have
\begin{eqnarray}
{\cal F}^{\mu\nu}_g&=&4\left(\nabla^{\mu}\nabla^{\nu}\phi\Box\phi-\nabla^\alpha\nabla^{(\mu}\phi\nabla_\alpha\nabla^{\nu)}\phi+ R^{\mu\alpha\beta\nu}\nabla_\alpha\phi\nabla_\beta\phi +\frac12X R^{\mu\nu} \right. \nonumber \\
&&\left.- 2R^{\alpha(\mu}\nabla^{\nu)}\phi\nabla_{\alpha}\phi+R^{\alpha\beta}\nabla_\alpha\phi\nabla_\beta\phi g^{\mu\nu}+\frac12R\left(\nabla^\mu\phi\nabla^\nu\phi-\frac12Xg^{\mu\nu}\right) \right) \nonumber \\
&&+ 2\left(\nabla_\alpha\nabla_\beta\phi\nabla^\alpha\nabla^\beta\phi-(\Box\phi)^2 \right)g^{\mu\nu} 
\end{eqnarray}
We introduce the divergence-free part of the Riemann tensor $P^{\alpha\beta\mu\nu}$ and compute the contraction
\begin{eqnarray}
 P^{\mu\alpha\beta\nu}\nabla_\alpha \phi \nabla_\beta \phi&=&   R^{\mu\alpha\beta\nu}\nabla_\alpha \phi \nabla_\beta \phi+R^{\alpha\beta}\nabla_{\alpha}\phi\nabla_\beta\phi g^{\mu\nu}-
 2R^{\alpha(\mu}\nabla^{\nu)}\phi\nabla_\alpha\phi \nonumber \\
 &&+R^{\mu\nu}X+\frac12R (\nabla^{\mu}\phi\nabla^{\nu}\phi -Xg^{\mu\nu})
 \end{eqnarray}
We finally get
\begin{eqnarray}
{\cal F}^{\mu\nu}_g&=&4\left(\nabla^{\mu}\nabla^{\nu}\phi\Box\phi-\nabla^\alpha\nabla^{(\mu}\phi\nabla_\alpha\nabla^{\nu)}\phi+ P^{\mu\alpha\beta\nu}\nabla_\alpha\phi\nabla_\beta\phi -\frac12X G^{\mu\nu} \right) \nonumber \\ 
&&+ 2\left(\nabla_\alpha\nabla_\beta\phi\nabla^\alpha\nabla^\beta\phi-(\Box\phi)^2 \right)g^{\mu\nu} 
\end{eqnarray}

While the scalar field equation takes the form
\begin{equation}
{\cal F}_{\phi}=-8G^{\mu\nu}\nabla_{\mu}\nabla_{\nu}\phi .
\end{equation}

\subsection{Boundary term and GHY Lagrangian}

The boundary term for this theory can be written as
\begin{eqnarray}
    \delta{\cal B}&=&\epsilon n_{\alpha}\left(4{\cal D}^{\mu\nu}\delta\Gamma^\alpha_{\mu\nu}-4{\cal D}^{\mu\alpha}\delta\Gamma^\nu_{\mu\nu}+2\left(\nabla^{\alpha}{\cal D}^{\mu\nu}-2\nabla^{\mu}{\cal D}^{\nu\alpha} +\nabla_{\beta}{\cal D}^{\alpha\beta}g^{\mu\nu}\right)\delta g_{\mu\nu} \right. \nonumber \\
    && \left.  +8G^{\alpha\mu}\nabla_{\mu}\phi \delta\phi \right) .
\end{eqnarray}
This can be cast in the form (\ref{boundary}) by means of the relations
\begin{eqnarray}
\delta \Gamma^{\eta}_{i j} &=&-\epsilon \delta K_{ij} \\
\delta \Gamma^{i}_{\eta j} &=& \delta h^{ik} K_{kj} + h^{ik}\delta K_{kj}\\
\label{deltagamma}
\delta \Gamma^{i}_{jk}&=&\frac{1}{2} h^{im}(D_j\delta h_{km} + D_k\delta h_{jm}-D_m\delta h_{jk}) \\
X&=&\epsilon(\partial_\eta\phi)^2+(D\phi)^2
\end{eqnarray}
From (\ref{DR}) and (\ref{deltagamma}) it can be seen that ${\cal B}_K^{ij}$ for this action depends only on $\nabla_\mu\phi$ and $g^{\mu\nu}$, and hence the corresponding GHY term must be linear in $K^{ij}$.

\begin{equation}
{\cal B}_K^{ij}=-4(\epsilon{\cal D}^{ij}+{\cal D}^{\eta\eta}h^{ij})
\end{equation}

Let us calculate
\begin{equation}
{\cal D}^{\eta i}\delta \Gamma^j_{ij}=\frac{\epsilon}{2}(D_k(\partial_\eta\phi D^k\phi h^{ij}\delta h_{ij})-D_k(\partial_\eta\phi D^k \phi)h^{ij}\delta h_{ij})
\end{equation}

The terms involving derivatives of ${\cal D}$ in $\delta {\cal B}$ can be written in Gaussian coordinates as follows
\begin{eqnarray}
{\cal B}_h^{ij}&=&4{\cal D}^{\eta\eta}K^{ij}+2\epsilon(D_k\partial_{\eta}\phi D^k\phi+\partial_\eta\phi D^2\phi)h^{ij}-4\nabla^i\nabla^j\phi\nabla^{\eta}\phi \nonumber\\
&&+2(\nabla^{\eta}\phi\Box\phi-\nabla_{\alpha}\phi\nabla^\eta\nabla^\alpha\phi)h^{ij}
\end{eqnarray}

Simplifying the above expressions, and decomposing normal and tangent derivatives, we get
\begin{eqnarray}
\label{BK1}
{\cal B}_K^{ij} &=& 4\epsilon((D\phi)^2h^{ij} - D^i\phi D^j\phi) \\
{\cal B}_h^{ij} &=& 2\left(-((\partial_\eta\phi)^2+\epsilon(D\phi)^2)K^{ij}-2\epsilon\partial_\eta\phi D^iD^j\phi+ \right. \nonumber\\
&&\left.\epsilon(2\partial_\eta\phi D^2\phi+K_{lm}D^l\phi D^m\phi+\epsilon K(\partial_\eta\phi)^2)h^{ij} \right)\\
{\cal B}_\phi&=& 4(\partial_\eta\phi(K^2-K^{ij}K_{ij}-\epsilon \hat{R})+2\epsilon(D_jK^{ij}-D^iK)D_i\phi) .
\end{eqnarray}
Note that in all these expressions there are no higher order derivatives of $\phi$ involving the normal coordinate, just first order.

Since (\ref{BK1}) does not depend on $\partial_{\eta}\phi$, and there are no $\partial_{\eta}K_{ij}$ terms, we can straightforwardly write the correspondent GHY Lagrangian
\begin{equation}
\label{GHY,S1}
{\cal L}_{GHY,S_1}=4\epsilon(D^i\phi D^j\phi-(D\phi)^2h^{ij})K_{ij} .
\end{equation}

\subsection{Junction conditions}

We first compute the variation of (\ref{GHY,S1}). Taking into account, after integration by parts 
\begin{equation}
f\delta((D\phi)^2)=-fD^i\phi D^j\phi \delta h_{ij}-2(D_ifD^i\phi+fD^2\phi)\delta\phi+2D_i(fD^i\phi\delta\phi),
\end{equation}
we obtain
\begin{eqnarray}
   \delta {\cal L}_{GHY,S_1} &=&4(D^i\phi D^j\phi-(D\phi)^2h^{ij})\delta K_{ij} + 8(D_iKD^i\phi+K D^2\phi-D_iD_j\phi K^{ij}-D_i\phi D_j K^{ij})\delta\phi \nonumber \\
   && + 4(KD^i\phi D^j\phi+(D\phi)^2K^{ij}-2K^{k(i} D^{j)}\phi D_k\phi)\delta h_{ij}
\end{eqnarray}
where we have discarded boundary of boundary terms stemming from the integration by parts of the variations of derivatives of the fields. The first term is the one that satisfies the definition of the GHY Lagrangian, while the remaining terms play a role in the junction conditions.  

If the shell does not contain sources of the scalar field then the quantity (\ref{Jphi})
\begin{equation}
{\cal J}_\phi=4((\partial_\eta\phi)(K^2-K_{ij}K^{ij}-\hat{R})+2KD^2\phi-2D_iD_j\phi K^{ij})
\end{equation}
must be continuous across the shell.

On the other hand, (\ref{Jh}) acquires the form
\begin{eqnarray}
{\cal J}^{ij}&=& 2(((D\phi)^2-(\partial_\eta\phi)^2)K^{ij}-2(\partial_\eta\phi)D^iD^j\phi+2KD^i\phi D^j\phi-4K^{k(i}D^{j)}\phi D_k\phi\nonumber \\
&& +(2(\partial_\eta\phi)D^2\phi+2K_{lm}D^l\phi D^m\phi+((\partial_\eta\phi)^2-(D\phi)^2)K)h^{ij}).
\end{eqnarray}
It is noteworthy that this quantity is purely algebraic and linear in $K_{ij}$, while being second order and quasilinear in $\phi$. The expression is quadratic in $\partial_\eta\phi$ and there are no higher order partial derivatives in the normal direction. 


\section{Analysis of $S_2$}
\label{S2app}

The variation of the integrand of $S_2$ reads

\begin{equation}
\label{S2var}
\delta \left(\sqrt{-g}\phi{\cal G}\right) = \phi\delta\left(\sqrt{-g}{\cal G}\right)+\sqrt{-g}{\cal G}\delta\phi 
\end{equation}
Here we can use the results of \cite{Davis03}
\begin{equation}
\label{GBvar}
\delta\left(\sqrt{-g}{\cal G}\right) = \sqrt{-g}\left({\cal H}^{\mu\nu}\delta g_{\mu\nu}+\nabla_\mu \Theta_{GB}^{\mu}(\delta g)\right),
\end{equation}
where ${\cal H}^{\mu\nu}$ is the Gauss-Bonnet field equations tensor (which vanishes identically in $4$ dimensions), and 
\begin{equation}
\Theta_{GB}^{\mu} = 4P^{\mu\alpha\beta\gamma}\nabla_{\gamma}\delta g_{\alpha\beta},
\end{equation}
where $P^{\mu\alpha\beta\gamma}$ is the divergence-free part of the Riemann tensor.
We can then insert (\ref{GBvar}) into (\ref{S2var}) and integrate by parts
\begin{equation}
\frac{1}{\sqrt{-g}}\phi\delta \left(\sqrt{-g}{\cal G}\right) = 4\left(- \nabla_{\mu}\phi P^{\mu\alpha\beta\gamma}\nabla_{\gamma}\delta g_{\alpha\beta} + \nabla_{\mu}(\phi P^{\mu\alpha\beta\gamma}\nabla_{\gamma}\delta g_{\alpha\beta})\right),
\end{equation}
where the second term of the RHS contributes to the boundary term of the theory and the first term can be integrated by parts once more, as follows
\begin{equation}
- \nabla_{\mu}\phi P^{\mu\alpha\beta\gamma}\nabla_{\gamma}\delta g_{\alpha\beta} = -\nabla_{\mu}( \nabla_{\gamma}\phi P^{\gamma\alpha\beta\mu}\delta g_{\alpha\beta}) + \nabla_{\gamma}\nabla_{\mu}\phi P^{\mu\alpha\beta\gamma}\delta g_{\alpha\beta},
\end{equation}
where we have used the fact that the all possible divergences of $P^{\alpha\beta\mu\nu}$ vanish. 

In this way, looking at (\ref{var}), we can write the variation of $S_2$ (take into account the global minus sign) as follows
\begin{eqnarray}
 {\cal F}_g^{\mu\nu} & =&- 4\nabla_{\beta}\nabla_{\alpha}\phi P^{\alpha\mu\nu\beta}\\
 {\cal F}_\phi& = & - {\cal G} .
\end{eqnarray}

\subsection{Boundary term and GHY Lagrangian}

The boundary term can be written in a covariant form
\begin{equation}
 \label{B2}
 \delta{\cal B} = 4\epsilon n_{\mu} \left(\nabla_{\gamma}\phi P^{\gamma\alpha\beta\mu}\delta g_{\alpha\beta}-\phi P^{\mu\alpha\beta\gamma}\nabla_{\gamma}\delta g_{\alpha\beta} \right)
\end{equation}

We now decompose this expression into the form (\ref{boundary}). Note that term $4\epsilon n_{\mu}P^{\mu\alpha\beta\gamma}\nabla_{\gamma}\delta g_{\alpha\beta}$ is the boundary variation for Gauss-Bonnet gravity \cite{Davis03}. This boundary variation must be written in its complete form, including the divergence \cite{Ramirez25}, since a non-constant scalar field would prevent this divergence from being total, so the second term of (\ref{B2}) can be written as
\begin{equation}
4\epsilon \phi n_{\mu}P^{\mu\alpha\beta\gamma}\nabla_{\gamma}\delta g_{\alpha\beta} = \phi({\cal B}^{ij}_{h,GB}\delta h_{ij}+{\cal B}^{ij}_{K,GB}\delta K_{ij}+ 4D_k(P^{\eta ijk}\delta h_{ij})) .
\end{equation}
Since the first term of (\ref{B2}) only contributes to ${\cal B}^{ij}_{h}$, all other components are determined by their Gauss-Bonnet counterparts as follows 
\begin{eqnarray}
{\cal B}_h^{ij}&=&-\phi {\cal B}^{ij}_{h,GB}+4D_k\phi P^{\eta ijk} + 4 P^{\alpha ij\eta}\nabla_{\alpha}\phi \\
{\cal B}_K^{ij}&=&-\phi {\cal B}_{K,GB}^{ij} \\
{\cal B}_{\phi}&=&{\cal B}_{\dot{\phi}}\;\;=\;\;0
\end{eqnarray}
where ${\cal B}^{ij}_{h,GB}$ and ${\cal B}_{K,GB}^{ij}$ are the correspondent coefficient for Gauss-Bonnet theory \cite{Ramirez25}, namely
\begin{eqnarray}
{\cal B}^{ij}_{h,GB}&=&4\epsilon\left(\frac12(K_{lm}K^{lm}-K^2)K^{ij}+KK^i_mK^{mj}-K^{ik}K^{jl}K_{kl}-K_{kl}\hat{R}^{iklj}+\frac12\hat{R}K^{ij}\right. \nonumber \\
&& \left.-2K^{(i}_k\hat{R}^{j)k} +2D_kD^{(i}K^{j)k}-D^2K^{ij}-D^iD^jK+(D^2K-D_kD_lK^{kl})h^{ij} \right) \nonumber \\
&& \\
{\cal B}^{ij}_{K,GB} &=& -4\left(2KK^{ij}-2K^{ik}K^j_k+(K^{lm}K_{lm}-K^2)h^{ij}-2\epsilon \hat{G}^{ij}\right). 
\end{eqnarray}
On the other hand, the term $4P^{\alpha ij\eta}\nabla_{\alpha}\phi$ can be cast into tangent and normal parts
\begin{equation}
\label{modS2}
4 P^{\alpha ij\eta}\nabla_{\alpha}\phi=4(P^{kij\eta}D_k\phi+P^{\eta ij \eta} \partial_\eta\phi),
\end{equation}
and the components of the divergence-free part of the Riemann tensor, after a Gauss-Codacci decomposition, can be written as 
\begin{eqnarray}
   P^{kij\eta} &=& \epsilon(D^kK^{ij}-D^iK^{jk}-2D_lK^{l[i}h^{k]j}+2D^{[i}Kh^{k]j})\\
   P^{\eta ij \eta} &=& K^i_m K^{jm}-KK^{ij}+\frac12(K^2-K_{lm}K^{lm})h^{ij}+\epsilon\hat{G}^{ij}.
\end{eqnarray}


We now propose a boundary action such that the boundary term for the supplemented theory vanishes under Dirichlet condition (i.e. all terms containing variations of normal derivatives of the fields vanish). We observe that the only relevant term for this purpose in (\ref{B2}) is the second one, and it is very similar to the analogue term in Gauss-Bonnet theory
\begin{equation}
\delta {\cal B}|_{\delta h=0} = -4\epsilon n_{\mu}\phi P^{\mu\alpha\beta\gamma}\nabla_{\gamma}\delta g_{\alpha\beta}|_{\delta h=0}=-\phi \delta {\cal B}_{GB}|_{\delta h=0}.
\end{equation}
The corresponding GHY action then must be \cite{Davis03}
\begin{equation}
{\cal L}_{GHY,S_2}=-\phi {\cal L}_{GHY,GB} .
\end{equation}

Explicitly
\begin{equation}
\label{GHY2}
{\cal L}_{GHY,S_2}=4\phi\left(\frac{1}{3}K^3+\frac{2}{3}K^{ij}K_{jk}K^k_i-K^{ij}K_{ij}K+2\epsilon\hat{G}^{ij}K_{ij}\right).
\end{equation}

\subsection{Junction conditions}

Since ${\cal B}_{\phi}=0$, (\ref{Jphi}) is determined by the variation of (\ref{GHY2}) (we take $\epsilon=1$)
\begin{equation}
\label{S2juncphi}
{\cal J}_{\phi}=4\left(\frac{1}{3}K^3+\frac{2}{3}K^{ij}K_{jk}K^k_i-K^{ij}K_{ij}K+2\hat{G}^{ij}K_{ij}\right).
\end{equation}

While ${\cal J}^{ij}$ can be written as
\begin{eqnarray}
    {\cal J}^{ij}&=&-\phi {\cal B}^{ij}_{h,GB}+4(2P^{kij\eta}D_k\phi+P^{\eta ij \eta} \partial_\eta\phi) \nonumber \\
    && +\frac{\delta(-\phi{\cal L}_{GHY,GB})}{\delta h^{ij}}-\frac{1}{2}\phi{\cal L}_{GHY,GB}h^{ij}, 
\end{eqnarray}
where for calculating $\delta(-\phi {\cal L}_{GHY,GB})$ one must also take into account the divergence in $\delta({\cal L}_{GHY,GB})$. Consider, in particular, the therm
\begin{equation}
\phi K_{ij}\delta\hat{G}^{ij} = \phi\left(K^{ij}-\frac12 K h^{ij}\right)\delta\hat{R}_{ij}+\phi\frac12(K\hat{R}^{ij}-\hat{R}K^{ij})\delta h_{ij}.
\end{equation}
Defining ${\cal K}^{ij}=\phi(K^{ij}-\frac12 K h^{ij})$ we can use an intrinsic version of (\ref{DR}) to express the first term of the RHS, after discarding boundary of boundary terms, as follows
\begin{equation}
\left(D_kD^{i} {\cal K}^{kj} - \frac{1}{2}D^2{\cal K}^{ij}-\frac12D_kD_l{\cal K}^{kl}h^{ij}\right)\delta h_{ij}.
\end{equation}
Making all the replacements we finally get 
\begin{eqnarray}
    \label{S2junch} 
    {\cal J}_h^{ij}&=& 4P^{\eta ij \eta} \partial_\eta\phi+4X^{ij}-\phi {\cal J}^{ij}_{GB} \\
    &=&4\partial_{\eta}\phi \left(K^i_m K^{jm}-KK^{ij}+\frac12(K^2-K_{lm}K^{lm})h^{ij}+\hat{G}^{ij}\right)+4X^{ij} , 
\end{eqnarray}
where $X^{ij}$ is a second order tensor on $\phi$ and a linear tensor in $K_{ij}$, namely
\begin{equation}
    X^{ij} = \left(K D^2\phi - K^{kl}D_kD_l\phi\right)h^{ij} - K^{ij}D^2\phi
  - K D^iD^j\phi + 2K_k{}^{(i}D^{j)}D^k\phi,
\end{equation}
and we have used the fact that ${\cal J}^{ij}_{GB}$, a purely algebraic in $K_{ij}$ expression \cite{Davis03}, vanishes for $3$-manifolds
\begin{eqnarray}
    {\cal J}^{ij}_{GB}&=&K^{ik}K^{jl}K_{kl}-\frac{1}{2}K_{lm}K^{lm}K^{ij} +\frac{1}{2}K^2K^{ij}-KK^i_mK^{jm} \nonumber \\&& +\left(\frac{1}{2}K_{lm}K^{lm}K-\frac{1}{6} K^3 +\frac{1}{3}K^{lm}K_{mk}K^k_l\right)h^{ij} -\hat{P}^{iklj}K_{kl} = 0.
\end{eqnarray}

We conclude that ${\cal J}_h^{ij}$ is purely algebraic and second order in $K^{ij}$, first order in normal derivatives of $\phi$, and second order in intrinsic derivatives of $\phi$.


\section{Analysis of $S_3$}
The variation of $S_3$ can be decomposed as 
\begin{equation}
 4\delta(\sqrt{-g}\Box\phi(\nabla\phi)^2)=4(\Box\phi(\nabla\phi)^2\delta(\sqrt{-g})+\sqrt{-g} (\nabla\phi)^2\delta(\Box \phi)+\sqrt{-g}\Box\phi\delta((\nabla\phi)^2)),   
\end{equation}
and the corresponding field equations can be written as
\begin{eqnarray}
 {\cal F}_g^{\mu\nu} & =& 4\left(2\nabla^{\mu}\nabla^{\alpha}\phi\nabla_{\alpha}\phi\nabla^{\nu}\phi-\Box\phi\nabla^{\mu}\phi\nabla^{\nu}\phi-\nabla^{\alpha}\nabla^{\beta}\phi\nabla_{\alpha}\nabla_{\beta}\phi g^{\mu\nu}\right)\\
 {\cal F}_\phi& = & 8(R^{\alpha\beta}\nabla_\alpha\phi\nabla_\beta\phi - (\Box\phi)^2 + \nabla^\alpha\nabla^\beta\phi\nabla_\alpha\nabla_\beta\phi).
\end{eqnarray}

\subsection{Boundary term and GHY Lagrangian}
The full expression of the boundary term is
\begin{eqnarray}
\label{B3}
 \delta{\cal B} & = & 4\epsilon n_{\mu} \left(g^{\mu\nu}X\delta(\nabla_{\nu}\phi)+2(\Box\phi\nabla^{\mu}\phi-\nabla^{\mu}\nabla^{\nu}\phi\nabla_{\nu}\phi) \delta\phi \right. \nonumber \\
 && + \left.X\left(\frac{1}{2}\nabla^{\mu}\phi g^{\alpha\beta}-g^{\mu\alpha}\nabla^{\beta}\phi\right)\delta g_{\alpha\beta} \right)
\end{eqnarray}
Since there are no variations of derivatives of the metric in this expression we have ${\cal B}^{ij}_K=0$. The non-trivial components are
\begin{eqnarray}
{\cal B}_h^{ij} &=& 2((\partial_\eta\phi)^3+\epsilon(D\phi)^2\partial_{\eta}\phi) h^{ij}
\\
{\cal B}_{\phi}&=& 8\epsilon(\epsilon K(\partial_{\eta}\phi)^2+(\partial_\eta\phi)D^2\phi-D^i\phi D_i(\partial_\eta\phi)+K^{ij}D_i\phi D_j\phi)\\
{\cal B}_{\dot{\phi}} &=& 4((\partial_\eta\phi)^2+\epsilon(D\phi)^2) 
\end{eqnarray}

The Lagrangian density ${\cal L}_{GHY}$ corresponding to the ${\cal B}_{\dot{\phi}}$ is
\begin{equation}
{\cal L}_{GHY,S3}=-4\left(\frac{1}{3}(\partial_\eta\phi)^3+\epsilon(D\phi)^2\partial_\eta\phi\right).
\end{equation}

\subsection{Junction conditions}
We first compute the variation of the GHY Lagrangian density for the shell ($\epsilon=1$)
\begin{eqnarray}
\delta{\cal L}_{GHY,S3}&=& -4((\partial_\eta\phi)^2+(D\phi)^2)\delta(\partial_\eta \phi)-4(\partial_\eta\phi)\delta((D\phi)^2) \nonumber \\
&&= -{\cal B}_{\dot{\phi}}\delta(\partial_\eta \phi)+4((\partial_{\eta}\phi)D^i\phi D^j\phi \delta h_{ij}+2(D_i(\partial_\eta\phi) D^i\phi+(\partial_{\eta}\phi) D^2\phi)\delta\phi) \nonumber \\
&&
\end{eqnarray}
We then obtain
\begin{equation}
{\cal J}_{\phi}=8( K(\partial_{\eta}\phi)^2+2(\partial_\eta\phi)D^2\phi+K^{ij}D_i\phi D_j\phi)
\end{equation}

And
\begin{equation}
{\cal J}^{ij}_h= 4(\partial_{\eta}\phi)\left(\frac{1}{3}(\partial_\eta\phi)^2h^{ij}+D^i\phi D^j\phi\right)
\end{equation}
which is dependent on first derivatives (both normal and intrinsic) of $\phi$, cubic on $\partial_{\eta}\phi$ and independent from $K^{ij}$.

\section{Analysis of $S_4$}
\begin{equation}
\delta(2(\nabla\phi)^4)=4X
\left(
-\nabla^\mu\phi\nabla^\nu\phi\,\delta g_{\mu\nu}
+
2\nabla^\mu\phi\,\delta(\nabla_\mu\phi)
\right)
\end{equation}

\begin{equation}
8X\nabla^\mu\phi\,\nabla_\mu\delta\phi
=
8\nabla_\mu\left(X\nabla^\mu\phi\,\delta\phi\right)
-
8\nabla_\mu\left(X\nabla^\mu\phi\right)\delta\phi
\end{equation}

\begin{eqnarray}
 {\cal F}_g^{\mu\nu} & =&-4X\nabla^{\mu}\phi\nabla^{\nu}\phi+X^2 g^{\mu\nu} \\
 {\cal F}_\phi& =& - 8 \nabla_{\mu}(X\nabla^{\mu}\phi)=-16\nabla^{\mu}\nabla^{\nu}\phi\nabla_{\mu}\phi\nabla_{\nu}\phi-8\Box\phi X   
\end{eqnarray}

\subsection{Boundary term}
The boundary term is
\begin{equation}
 \label{B4}
 \delta{\cal B} = 8\epsilon n_{\mu}(X\nabla^{\mu}\phi\delta\phi),
\end{equation}
then the only non-trivial component is
\begin{equation}
{\cal B}_{\phi}=8((\partial_\eta\phi)^3+\epsilon(D\phi)^2\partial_\eta\phi).    
\end{equation}
Since in (\ref{B4}) there are no variations of normal derivatives there is no need of a GHY Lagrangian.

\subsection{Junction conditions}

This term will only contribute to the scalar junction condition, that is
\begin{equation}
{\cal J}_{\phi}= 8((\partial_\eta\phi)^3+(D\phi)^2\partial_\eta\phi)
\end{equation}
must be continuous across the shell.


\end{document}